\documentclass[amsmath,amssymb,pra,twocolumn,superscriptaddress,aps,10pt]{revtex4-2}
\usepackage{graphicx}
\usepackage{dcolumn}
\usepackage{bm}
\usepackage{booktabs}
\usepackage{physics}
\usepackage{upgreek}
\usepackage{silence}
\usepackage[dvipsnames]{xcolor}
\usepackage{siunitx}
\usepackage[colorlinks,linkcolor=blue,anchorcolor=blue,citecolor=blue]{hyperref}
\AtBeginDocument{\RenewCommandCopy\qty\SI}

\AtBeginDocument{%
    \heavyrulewidth=.08em
    \lightrulewidth=.05em
    \cmidrulewidth=.03em
    \belowrulesep=.65ex
    \belowbottomsep=0pt
    \aboverulesep=.4ex
    \abovetopsep=0pt
    \cmidrulesep=\doublerulesep
    \cmidrulekern=.5em
    \defaultaddspace=.5em
}

\begin{document}

\title{Two-Photon Rovibrational Absorption Spectroscopy in Water Vapor}

\newcommand{\UCL}{Institute of Condensed Matter and Nanosciences, Universit\'e catholique de Louvain, BE-1348  Louvain-la-Neuve, Belgium}
\newcommand{\VU}{Department of Physics and Astronomy, LaserLab, Vrije Universiteit, De Boelelaan 1100, 1081 HZ Amsterdam, The Netherlands}

\author{Arth\'emise Altman}
\affiliation{\UCL}

\author{Frank M. J. Cozijn}
\affiliation{\UCL}

\author{Alexandr S. Bogomolov}
\affiliation{\UCL}

\author{Matthieu Génévriez}
\affiliation{\UCL}

\author{Roland T\'obi\'as}
\affiliation{Department of Chemistry, University of Vermont, Burlington, VT, 05405, USA}

\author{Attila G. Cs\'asz\'ar}
\affiliation{Institute of Chemistry, ELTE E\"otv\"os Lor\'and University, H-1518 Budapest, P.O. Box 32, Hungary}

\author{Wim Ubachs}
\affiliation{\VU}

\author{Cl\'ement Lauzin}
\email{clement.lauzin@uclouvain.be}
\affiliation{\UCL}

\begin{abstract}
Using the wavelength-modulated NICE-OHMS detection technique, Doppler-free measurements of intracavity two-photon absorption resonances of H$_2{}^{16}$O, resulting in a few kHz accuracy, are reported in the wavelength range near $1.39$ $\upmu$m.
Pressure- and power-induced line broadening and shifts are investigated and compared to results from single-photon Lamb dip measurements.
Two-photon line strengths are quantitatively assessed and compared to predictive calculations, where the detuning of a near-resonant intermediate quantum state is the decisive parameter.
Good agreement is found for the non-resonant intermediates.
Strong additional signal enhancement is observed in cases where the intermediate-state detuning lies within the Doppler profile of the corresponding one-photon transition.
Precision measurements of parity-conserving two-photon transitions contribute to refining the ultrahigh-accuracy spectroscopic network of H$_2{}^{16}$O.
The small set of newly determined, highly accurate data serves to update and correct transitions in the wavenumber range of $13\,800-14\,800$~cm$^{-1}$, forming part of prevailing spectroscopic networks of H$_2{}^{16}$O.
\end{abstract}

\date{\today}

\maketitle

\section{Introduction}
\label{sec:Intro}

In the past decades, cavity-enhanced absorption techniques have been used for the detection of molecules in various environments.
The applications include trace gas detection~\cite{foltynowiczCavityenhancedOpticalFrequency2013}, characterization of plasmas~\cite{reuterReviewVUVMIR2015}, probing chemical dynamics~\cite{thomasTiltingGroundstateReactivity2019}, collision-induced absorption~\cite{spieringCollisionInducedAbsorption2012}, Doppler thermometry~\cite{gottiCavityringdownDopplerbroadeningPrimary2018}, quantitative Rayleigh scattering~\cite{nausExperimentalVerificationRayleigh2000}, measurements of isotopic ratios~\cite{kerstelAdvancesLaserbasedIsotope2008}, radiocarbon dating~\cite{dellisantiPreciseRadiocarbonDetermination2022}, and assessing the structure of molecules~\cite{zhaoStructureDeterminationNonlinear2011}.
High intracavity circulating powers of counter-propagating beams allow for saturated absorption measurements of Lamb dips, reaching accuracies of a few kHz and probing fundamental physics~\cite{taoDeterminationProtonElectronMass2018,cozijnLambDipQuadrupole2023}.
For a review of cavity-enhanced optical techniques in high-resolution spectroscopy, the reader is referred to Ref.~\citenum{gianfraniAdvancesCavityenhancedMethods2024}.

Doppler-free molecular TPA was demonstrated in external enhancement cavities several decades ago, in both the visible and mid-infrared spectral regions~\cite{riedleHomogeneousLinewidths1984,herlemontDopplerfreeTwophoton1984}.
Cavity-enhanced TPA was subsequently used for optical-frequency-comb-referenced absolute frequency metrology~\cite{amyKleinAbsoluteFrequency2005}.
More recently, Lehmann proposed a near-resonant rovibrational implementation of two-photon cavity-ring-down spectroscopy for selective trace-gas detection~\cite{lehmannResonanceEnhancedTwophoton2019}, and related high-finesse-cavity experiments have since been reported~\cite{zhaoDopplerfreeTwophotonCavity2020,liuMidinfraredCavityEnhancedTwoPhoton2025,liuTraceMolecularDetection2025,tanDetecting14CO2Twophoton2026,altmanSubmitted2026}.

Although two-photon absorption is intrinsically weaker than linear one-photon absorption, this disadvantage is partly offset when it is compared with the narrow Lamb-dip feature observed in saturation spectroscopy.
A Lamb dip is produced predominantly by molecules with longitudinal velocities near $v_z=0$, whereas Doppler-free TPA with counterpropagating photons can involve molecules across the full longitudinal velocity distribution. 
Both techniques therefore yield Doppler-free resonances and provide competitive approaches to precision spectroscopy.
As shown below, under conditions where pressure broadening is negligible or small, and the observed linewidth is governed by transit-time broadening, the TPA resonances are narrower.

\begin{figure*}[htb]
    \centering
    \includegraphics[width=1\linewidth]{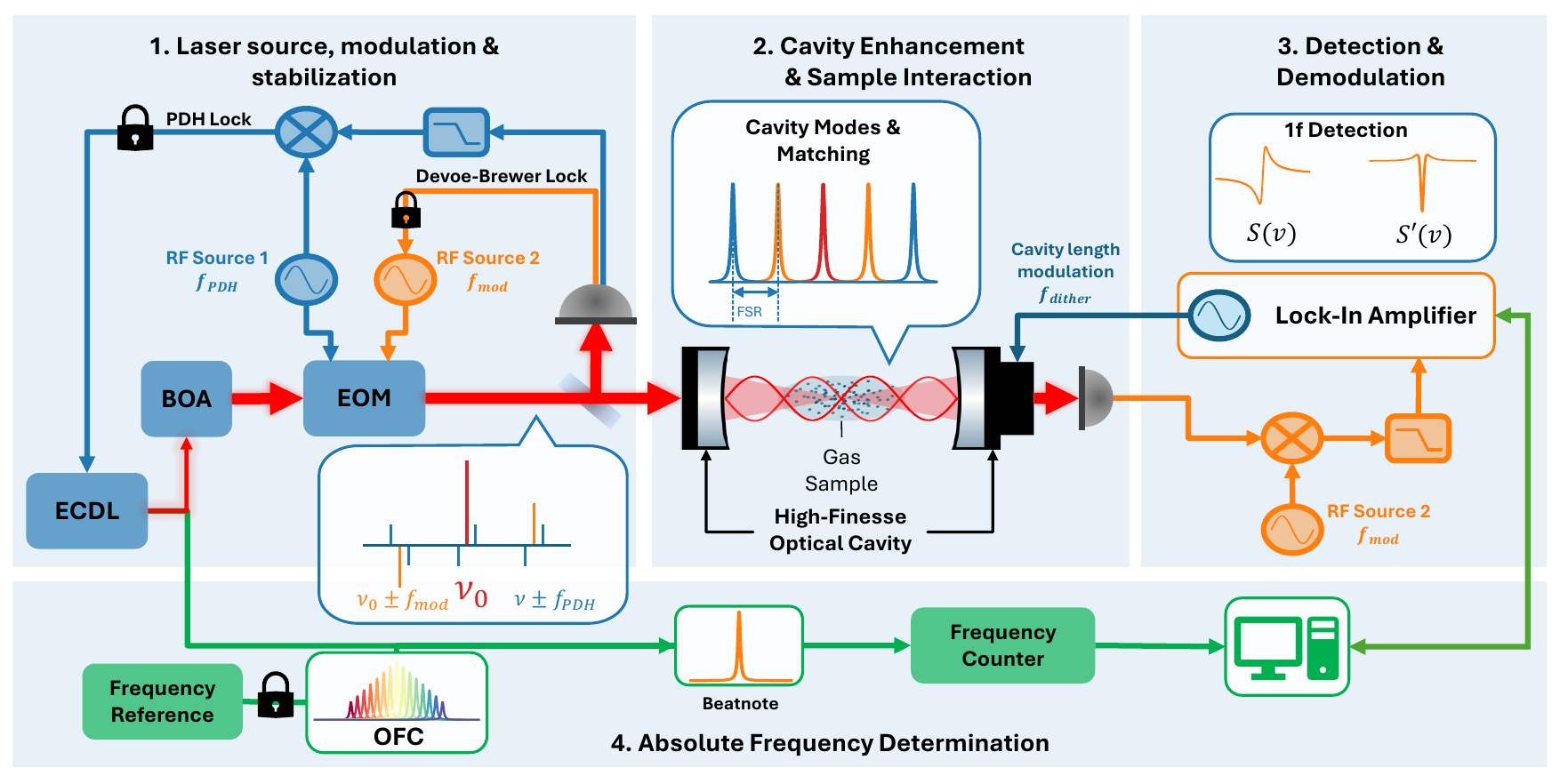}
    \caption{
    Scheme of the wm-NICE-OHMS set-up used in the present study. 
    ECDL: External Cavity Diode Laser, BOA: Booster Optical Amplifier, EOM: Electro-Optic Modulator, OFC: Optical Frequency Comb.
    Panel 1: the laser source, an ECDL amplified with a BOA, is modulated at two frequencies: $f_{\rm PDH}$ the modulation frequency for the Pound-Drever-Hall (PDH) locking of the ECDL on the ultra-stable cavity, and $f_{\rm FSR}$, a modulation frequency matching the free spectral range of the cavity, allowing the injection of the modulation sidebands into the cavity for Cavity Enhanced Frequency Modulation Spectroscopy. 
    Panel 2: cavity enhancement of the laser power and interaction time, obtained through a High-Finesse Optical Cavity ($\mathcal{F}\approx150,000$). The gas sample (water) is pressure-stabilized. 
    Panel 3: wavelength-modulation to the cavity through the Lock-in Amplifier in order to achieve 1f detection, eliminating low-frequency noise. 
    Panel 4: absolute frequency determination using a frequency comb laser (Toptica DFC Core+), locked to a frequency reference (GPS-Disciplined Quartz Oscillator), beating with the ECDL. 
    The beating frequency is measured using a frequency counter.}
    \label{fig:setup}
\end{figure*}

Water, an asymmetric-top molecule with a dense level structure spanning a wide spectral range, is an excellent benchmark system for the systematic investigation of TPA resonances.
This is in contrast to the linear N$_2$O~\cite{zhaoDopplerfreeTwophotonCavity2020} and CO$_2$ molecules~\cite{liuMidinfraredCavityEnhancedTwoPhoton2025, liuTraceMolecularDetection2025, tanDetecting14CO2Twophoton2026}, where only a single two-photon transition in a vibrational band was sufficiently intense to be observed.
Here, we systematically investigate the spectral characteristics of 13 TPA resonances in H$_2{}^{16}$O, including their pressure- and power-broadening behavior.
Particular attention is paid to the effect of the intermediate-state detuning from the halfway energy of the two-photon transition.
We also examine cases in which Doppler-shifted one-photon transitions become resonant for selected molecular velocity classes.

The TPA study of water is considerably facilitated by the fact that several databases and ultrahigh-accuracy spectroscopic networks have been developed for this benchmark species~\cite{polyanskyExoMolMolecularLine2018,tobiasSpectroscopicnetworkassistedPrecisionSpectroscopy2020,furtenbacherW2024DatabaseWater2024}.
The latest dataset \cite{furtenbacherW2024DatabaseWater2024} enables accurate predictions of TPA resonances in the set wavelength range of the present experimental setup around 1.39 $\upmu$m~\cite{tobiasSpectroscopicnetworkassistedPrecisionSpectroscopy2020, dioufUltrapreciseRelativeEnergies2022}.
Narrow TPA spectral features are observed, for which the frequencies can be determined to a few kHz accuracy.
Parity conservation in coherent two-photon absorption leads to a novel tool to extend the ultrahigh-accuracy spectroscopic network of H$_2$O~\cite{tobiasAllPathsLead2024, ubachsNetworkApproachAccurate2024}.

\section{Experimental setup}

The experiments, based on the technique of wavelength-modulated noise-immune cavity-enhanced optical heterodyne molecular spectroscopy (wm-NICE-OHMS), were carried out in the same setup used previously for the measurements of saturated absorptions~\cite{tobiasSpectroscopicnetworkassistedPrecisionSpectroscopy2020,dioufUltrapreciseRelativeEnergies2022, cozijnLambDipQuadrupole2023, cozijnOpticallyDerivedRadioFrequency2026}.
The spectroscopy laser is an external cavity diode laser (ECDL, Toptica DL Pro) running at wavelengths near 1.39 $\upmu$m, and is further amplified using a booster optical amplifier (BOA). 
A double-frequency modulation scheme is employed with sideband frequencies at 404 MHz (matching the free-spectral-range of the cavity) and a low frequency (1.2 kHz) wavelength modulation by dithering a cavity mirror mounted on a piezo. Double demodulation is accomplished by an advanced lock-in amplifier (Zurich Instruments).
A frequency comb laser locked to a GPS-disciplined Quartz Oscillator (OCXO) warrants absolute calibration to the kHz level.
A pictorial representation of the experimental setup and the involved measurement techniques is displayed in Fig.~\ref{fig:setup}.
All measurements are performed at 300 K, and the pressure is stabilized within 2$\%$ of its set value using a Proportional/Integral controller running on an Arduino R4 Minima that reads the sample pressure through a temperature controlled capacitive gauge (Pfeiffer CMR 375) and acts on the injection of the sample in the cavity through a solenoid valve (Bürkert type 2871)~\cite{kassi20R0R12022a, collignonPrecisionMicrowaveSpectroscopy2026}. 
The intracavity circulating power is derived from the power transmitted through the cavity, $P_{\rm ic} = P_{\rm out}/T$, where $T \approx 17.5$~ppm is the transmission of the output mirror as measured by the manufacturer (Layertec).
The nominal cavity waist size is 0.71~mm.

\vspace{-0.5cm}
\section{Measurement Results}

\subsection{Spectral recordings}

\begin{figure*}[t]
    \centering
    \includegraphics[width=0.9\textwidth]{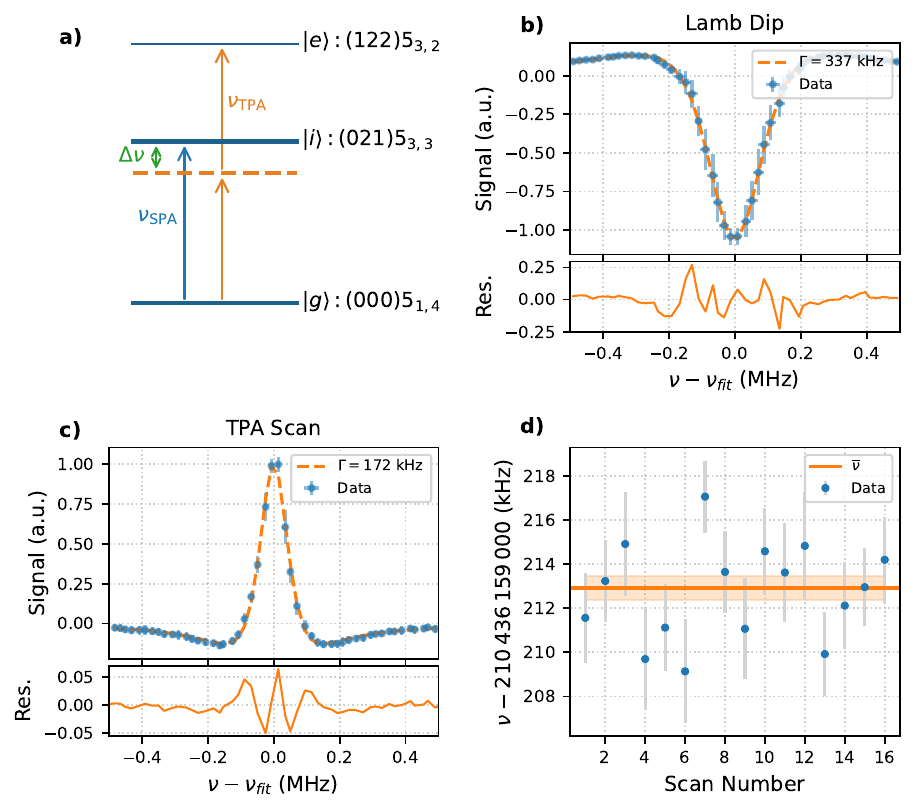}
    \caption{
    Single-photon absorption (SPA) and two-photon absorption (TPA) spectra recorded with a wm-NICE-OHMS spectrometer.
    Res. represents residuals from a line-shape fit.
    (a) Level scheme indicating the SPA and TPA transitions equipped with the standard rovibrational quantum number set $(v_1\,v_2\,v_3)J_{K_a,K_c}$. 
    (b) Single Lamb dip scan of the $(0\,2\,1)5_{3,3} \leftarrow (0\,0\,0)5_{1,4}$ transition fitted according to Eq.~(\ref{eq:fit_func}), obtained at 0.2 Pa pressure and 8.6 W intracavity circulating power. 
    (c) Single TPA scan of the $(1\,2\,2)5_{3,2} \leftarrow (0\,0\,0)5_{1,4}$ resonance fitted according to Eq.~(\ref{eq:fit_func}), recorded at 0.5 Pa pressure and 234 W intracavity circulating power. 
    (d) Weighted mean (orange line) of the fitted line centers obtained from the individual TPA scans (blue dots, obtained here at 0.2 Pa pressure and 183 W of intracavity power) and standard error of the mean (orange filled area).}
    \label{fig:Fit_analysis}
\end{figure*}

Prior to the measurement campaign, calculations were performed to predict the frequency of possible TPA resonances in H$_2$O exhibiting small detunings from an intermediate level 
that provides enhancement of the TPA intensity.
For this, the highly accurate (to a few kHz) spectroscopic network in the 4th polyad range, built previously from Lamb dip spectroscopy, was used~\cite{tobiasSpectroscopicnetworkassistedPrecisionSpectroscopy2020,dioufUltrapreciseRelativeEnergies2022,tobiasAllPathsLead2024,ubachsNetworkApproachAccurate2024,altmanPreciseFrequenciesH2162025}.
Levels in the two-photon excitation range were gathered from less accurate databases, yielding deviations of up to $\approx 60$ MHz from the present measurements~\cite{polyanskyExoMolMolecularLine2018, furtenbacherW2024DatabaseWater2024}.
These deviations, along with the combined uncertainties derived from the upper and lower states of Ref.~\cite{furtenbacherW2024DatabaseWater2024}, are given in Table~\ref{tab:final_frequencies} under the column W2024.
In these calculations, a restriction was imposed on the wavelength capture range of the spectroscopy laser and the booster amplifier, as well as on the mirror reflectivity window.

\begin{table*}[ht] 
    \centering
    \caption{
        Results of experimental frequency determinations for the two-photon absorption (TPA) resonances with uncertainty, rovibrational assignment of ground and excited states as well as enhancing intermediate levels with detuning $\Delta \nu=\nu_{\rm SPA}-\nu_{\rm TPA}$.
        The last two columns compare with predictions from the W2024-H$_2{}^{16}$O energy levels~\cite{furtenbacherW2024DatabaseWater2024}, expressed as per-photon frequencies $\nu_{\rm TPA}=(E_e-E_g)/(2h)$; deviations (Dev.) are $\nu_{\rm TPA}^{\rm exp}-\nu_{\rm TPA}^{\rm W2024}$.
        Frequencies with a reported pressure-shift coefficient $c_p$ are extrapolated to zero pressure, and all frequencies are corrected for the second-order Doppler shift of 0.5~kHz (0.6~kHz for the near-resonant lines marked (*), see Sec.~\ref{sec:nearres}). The value for TPA.12 is taken from Ref.~\cite{altmanSubmitted2026}. All uncertainties are at $1\sigma$.
        Lines that exhibit a one-photon resonance within the Doppler profile are indicated by (*).}
    \label{tab:final_frequencies}
    \begin{tabular}{@{} l c c c c c c c c @{}} 
        \toprule
        Line tag & \multicolumn{3}{c}{NICE-OHMS (this work)} & Rovibrational & Intermediate & Detuning & \multicolumn{2}{c}{W2024} \\ 
        \cmidrule(lr){2-4} \cmidrule(lr){8-9}
        & TPA frequency & Unc. & $c_p$ & assignment & state & $\Delta \nu$ & Dev. & Unc. \\ 
        & (kHz) & (kHz) & (\si{kHz/Pa}) & & & (GHz) & (MHz) & (MHz) \\ 
        \midrule
        TPA.1     & $210\,436\,159\,213.8$ & $\phantom{0}3.1$ & $-1.2 \pm 2.4$          & $(1\,2\,2)5_{3,2} \leftarrow (0\,0\,0)5_{1,4}$ & $(0\,2\,1)5_{3,3}$ & $\phantom{-}\phantom{00}5.37$ & $-61.2$ & $10.6$ \\
        TPA.2     & $210\,804\,555\,099.8$ & $\phantom{0}3.9$ & $\phantom{-}0.7 \pm 5.5$ & $(1\,0\,3)3_{0,3} \leftarrow (0\,0\,0)4_{3,1}$ & $(2\,0\,0)4_{0,4}$ & $\phantom{-}\phantom{00}2.20$ & $-31.6$ & $\phantom{0}2.1$ \\
        TPA.3     & $210\,957\,622\,192.7$ & $\phantom{0}3.6$ & $-3.3 \pm 2.8$          & $(0\,0\,4)6_{3,4} \leftarrow (0\,0\,0)7_{5,2}$ & $(2\,0\,0)7_{4,3}$ & $\phantom{00}{-0.91}$          & $-48.8$ & $13.6$ \\
        TPA.4     & $211\,807\,563\,179.9$ & $\phantom{0}4.0$ & $-1.5 \pm 2.9$          & $(2\,0\,2)2_{2,1} \leftarrow (0\,0\,0)3_{2,1}$ & $(2\,0\,0)2_{1,2}$ & $\phantom{-}\phantom{0}11.75$ & $-16.4$ & $\phantom{0}0.9$ \\
        TPA.5     & $215\,326\,567\,337.5$ & $44.1$           &                         & $(0\,0\,4)4_{1,4} \leftarrow (0\,0\,0)4_{3,2}$ & $(1\,0\,1)5_{1,5}$ & $\phantom{0}{-10.97}$          & $-21.8$ & $\phantom{0}1.6$ \\
        TPA.6     & $215\,410\,065\,294.5$ & $43.1$           &                         & $(1\,0\,3)3_{2,1} \leftarrow (0\,0\,0)3_{1,3}$ & $(1\,0\,1)2_{1,2}$ & $\phantom{0}{-70.66}$          & $-14.9$ & $\phantom{0}1.3$ \\
        TPA.7     & $215\,426\,787\,341.9$ & $44.8$           &                         & $(2\,0\,2)6_{3,4} \leftarrow (0\,0\,0)6_{1,6}$ & $(2\,0\,0)5_{2,3}$ & $\phantom{0}{-14.09}$          & $-22.0$ & $\phantom{0}4.3$ \\
        TPA.8     & $215\,947\,582\,305.7$ & $46.8$           &                         & $(0\,2\,3)6_{6,0} \leftarrow (0\,0\,0)5_{5,0}$ & $(1\,0\,1)5_{5,1}$ & $\phantom{-}\phantom{0}19.61$ & $-14.6$ & $15.0$ \\
        TPA.9     & $216\,770\,841\,795.0$ & $\phantom{0}2.5$ & $-3.3 \pm 2.9$          & $(1\,0\,3)4_{4,0} \leftarrow (0\,0\,0)3_{3,0}$ & $(1\,0\,1)3_{3,1}$ & $\phantom{-}\phantom{0}41.45$ & $-21.4$ & $\phantom{0}2.4$ \\
        TPA.10$^*$& $216\,845\,892\,605.8$ & $13.8$           &                         & $(1\,2\,2)6_{5,2} \leftarrow (0\,0\,0)5_{1,4}$ & $(2\,0\,0)5_{2,3}$ & $\phantom{00}{-0.34}$          & $-42.5$ & $15.0$ \\
        TPA.11    & $216\,968\,918\,253.0$ & $\phantom{0}2.8$ & $-2.6 \pm 3.3$          & $(0\,0\,4)1_{1,1} \leftarrow (0\,0\,0)2_{1,1}$ & $(2\,0\,0)2_{2,0}$ & $\phantom{0}{-25.70}$          & $-28.3$ & $16.3$ \\
        TPA.12    & $217\,911\,659\,786.0$ & $\phantom{0}2.3$ & $-2.8 \pm 1.2$          & $(0\,0\,4)0_{0,0} \leftarrow (0\,0\,0)0_{0,0}$ & $(1\,0\,1)1_{0,1}$ & $\phantom{-}127.39$           & $-45.9$ & $17.2$ \\
        TPA.13$^*$& $218\,682\,846\,709.8$ & $\phantom{0}10.4$ & $-0.6\pm 5.5$         & $(0\,0\,4)2_{1,1} \leftarrow (0\,0\,0)1_{1,1}$ & $(2\,0\,0)2_{2,0}$ & $\phantom{-}\phantom{00}0.33$ & $-28.1$ & $18.3$ \\
        \bottomrule
    \end{tabular}
\end{table*}

The list of 13 investigated two-photon transitions, selected based on low detunings and computed two-photon transition strengths (see Sec.~\ref{sec:scaling}), is given in Table~\ref{tab:final_frequencies}. 
It includes the transition TPA.12, which directly probes the $4\nu_3$ band origin from the $(v_1\,v_2\,v_3)J_{K_a,K_c}=(0\,0\,0)0_{0,0}$ \textit{para}-H$_2{}^{16}$O ground state~\cite{altmanSubmitted2026}.
There are two lines in the list, TPA.10 and TPA.13, for which the magnitude of the detuning $\Delta \nu$ is smaller than the Doppler full width at half maximum (FWHM; $\Gamma_D \approx 635$ MHz).

Figure~\ref{fig:Fit_analysis} shows examples of spectral recordings obtained with the wm-NICE-OHMS method for both a single-photon Lamb dip (panel b) and a TPA resonance (panel c). 
As follows from the level scheme (panel a), the single-photon absorption (SPA) line probes the same ground-state level as the TPA resonance TPA.1, $\ket{g} \equiv (0\,0\,0)5_{1,4}$.
The virtual intermediate resonance state is detuned by 5.37 GHz from the SPA excited level, $\ket{i} \equiv (0\,2\,1)5_{3,3}$. 
Individual TPA spectral scans were taken over 8 min at typical pressures in the range of $0.1-1.0$ Pa and intracavity circulating powers at the carrier frequency of about $150-180$ W.
A clear feature for assigning TPA resonances is the sign reversal of the signal; 
while Lamb dips represent reduced absorption, TPA resonances have the signature of enhanced absorption.
The TPA resonance displayed exhibits a narrower linewidth (172 kHz) than the Lamb dip (337 kHz), even though the TPA spectrum is recorded at a higher pressure.
As discussed in detail in Ref.~\citenum{altmanSubmitted2026}, residual pressure broadening and the finite wavelength-modulation amplitude smooth the sharp transit-time-limited TPA cusp predicted by Lehmann~\cite{Lehmann2021} in such a way that the measured $1f$ demodulation profile is well approximated by the derivative of a dispersive Lorentzian. 
The spectra are therefore fitted using the functional form~\cite{cozijnOpticallyDerivedRadioFrequency2026}:
\begin{equation}
    S(\nu) = A \frac{\mathit{\Gamma}^2 - 4(\nu - \nu_{\mathrm{fit}})^2}{(\mathit{\Gamma}^2 + 4(\nu - \nu_{\mathrm{fit}})^2)^2} + B.
    \label{eq:fit_func}
\end{equation}
In Eq.~(\ref{eq:fit_func}), $S(\nu)$ is the demodulated signal as a function of frequency $\nu$, and the fit parameters are the line center $\nu_{\mathrm{fit}}$, the line-shape scaling coefficient $A$, the FWHM linewidth parameter $\mathit{\Gamma}$, and a constant vertical offset $B$.
It is noted that the amplitude prefactor $A$ is a scaling factor rather than the peak-to-peak amplitude of the signal.
Spectra for the TPA resonances are measured in multiple recordings, and the resulting fit centers are then averaged to extract the transition frequency under specific pressure and intracavity power conditions, as shown in Fig.~\ref{fig:Fit_analysis}(d).

All spectra are recorded alternately in the directions of increasing and decreasing laser frequency, with equal numbers of scans in both directions, so that a possible scan-direction-dependent offset of the fitted line center, arising from the finite response time of the frequency lock and of the lock-in detection, cancels in the average.
No significant line-shape asymmetries, such as could be induced by the wavelength dither or by residual amplitude modulation, are observed in the recorded spectra.

\subsection{Frequency metrology}
\label{sec:metrology}

The frequency metrology is identical to that of our other recent studies on water~\cite{altmanPreciseFrequenciesH2162025,altmanSubmitted2026}.
The frequency axis of the spectra is obtained by counting the beat note between the cavity-locked spectroscopy laser and an optical frequency comb (Toptica DFC Core+), whose repetition rate is stabilized to a GPS-disciplined quartz oscillator (Jackson Labs Fury).
While the GPS disciplining ensures long-term accuracy, it induces short-term frequency excursions of the oscillator of up to $1\times10^{-10}$, corresponding to about 20~kHz at the optical frequencies probed here~\cite{altmanSubmitted2026}.
This contribution is statistical in nature and is averaged down by recording a series of at least 16 scans for each setting of pressure and intracavity power, see Fig.~\ref{fig:Fit_analysis}(d).
The statistical uncertainty of each of these measurements is taken as the standard error of the mean of the fitted line centers, combined in quadrature with a residual clock instability of 0.9~kHz~\cite{altmanPreciseFrequenciesH2162025}, and typically amounts to 1--2~kHz.
These uncertainties are used as weights in the pressure extrapolations discussed below.

\subsection{Systematic effects on TPA resonance frequencies}
\label{syst-unc}

There are a number of possible causes for systematic frequency shifts of TPA resonances.
Power-induced shifts were assessed, and similar to previous studies on Lamb dips~\cite{altmanPreciseFrequenciesH2162025} and a detailed study of a single TPA water transition, TPA.12~\cite{altmanSubmitted2026}, this effect was found to be negligibly small for the targeted accuracy, \textit{i.e.}, less than 1~kHz.

\begin{figure}[b!]
    \centering
    \includegraphics[width=\linewidth]{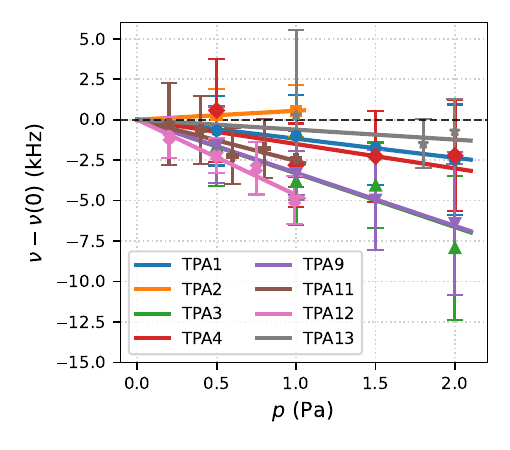}
    \caption{
        Measured pressure shifts of selected TPA transitions.
        The lines represent fits to Eq.~\eqref{eq:2d_fit}, from which the pressure-shift coefficients $c_p$ listed in Table~\ref{tab:final_frequencies} are determined.}
    \label{fig:P_shifts}
\end{figure}

However, pressure-induced shifts do have a larger effect.
For this reason, pressure-dependent recordings were performed for a number of TPA lines in the range of $0.1-2.0$ Pa.
The results are presented in Fig.~\ref{fig:P_shifts}.
Linear frequency shifts were found to occur that could be fitted to the expression:
\begin{equation}
    \nu(p) = \nu(0) + c_p p ,
    \label{eq:2d_fit}
\end{equation}
where $p$ is the pressure and $c_p$ is the linear pressure-shift coefficient (in kHz\,Pa$^{-1}$). 
The intercept, $\nu(0)$, represents the extrapolated frequency at the zero-pressure limit at $T = 300$~K.
Results of this pressure assessment for some TPA resonances are presented in Fig.~\ref{fig:P_shifts} with fitted values for the $c_p$ coefficients indicated in Table \ref{tab:final_frequencies}.
The measured coefficients are small, $|c_p| < 4$~kHz\,Pa$^{-1}$, and only marginally significant: most are consistent with zero within their uncertainties.
They lie well within the range of $|c_p| < 20$~kHz\,Pa$^{-1}$ found previously for SPA Lamb dips~\cite{tobiasSpectroscopicnetworkassistedPrecisionSpectroscopy2020}.
For lines for which no pressure shift was explicitly measured, this value of 20~kHz\,Pa$^{-1}$ was taken as a conservative upper bound.
These lines were recorded at a single pressure $p$, chosen according to their strength (2~Pa for the weak lines TPA.5--TPA.8 and 0.2~Pa for the strong line TPA.10), and are listed without pressure correction.
The maximum possible shift, $|c_p|\,p$, is added linearly to their statistical uncertainty, leading to the larger uncertainties listed in Table~\ref{tab:final_frequencies}.

\begin{figure*}[ht]
    \centering
    \includegraphics[width=0.85\linewidth]{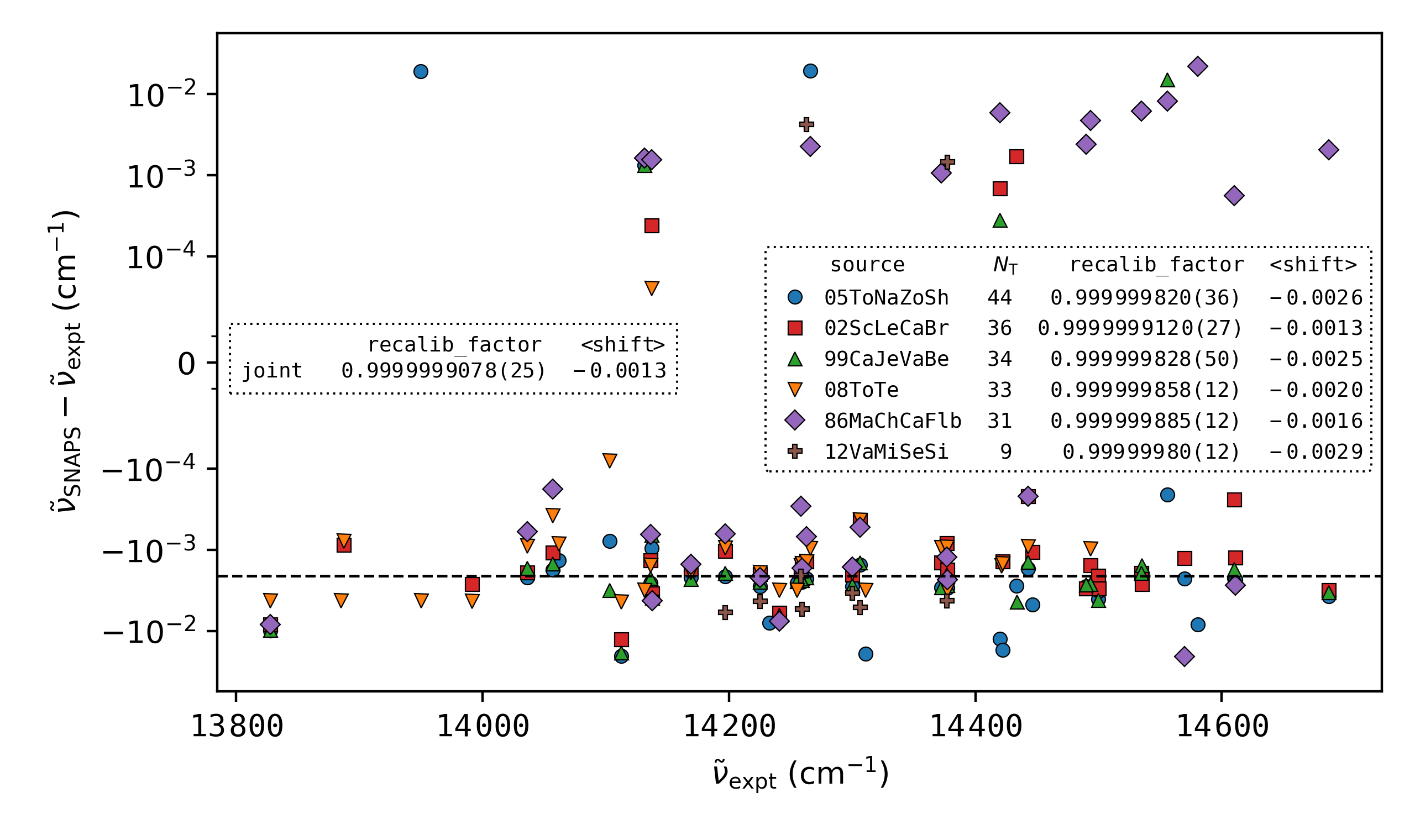}
    \vspace{-0.7cm}
    \caption{\hspace*{-0.1cm}
        Deviations of the 187 previously measured SPA positions contained in the W2024 dataset~\cite{furtenbacherW2024DatabaseWater2024} from their SNAPS-based counterparts around 14\,000~cm$^{-1}$.
        The vertical axis is symmetric-logarithmic, and its linear region is narrower than the smallest deviation, $4\times10^{-5}$~cm$^{-1}$.
        Only the six sources containing at least five measured lines are shown: 05ToNaZoSh~\cite{05ToNaZoSh}, 02ScLeCaBr~\cite{02ScLeCaBr}, 99CaJeVaBe~\cite{99CaJeVaBe}, 08ToTe~\cite{08ToTe}, 86MaChCaFlb~\cite{86MaChCaFlb}, and 12VaMiSeSi~\cite{12VaMiSeSi}.
        $N_{\rm T}$ is the number of lines, while \texttt{recalib\_factor} denotes the multiplicative recalibration factor of the source, with its uncertainty in the last two digits given in parentheses, obtained from a least-squares fit in which each line is weighted by the inverse square of its W2024 uncertainty~\cite{furtenbacherW2024DatabaseWater2024}.
        $\langle{\rm shift}\rangle$ is the mean position correction, in cm$^{-1}$, implied by this factor.
        The left box gives the result of a joint fit over all 187 lines, while the dashed horizontal line marks the mean shift of the plotted points.}
    \label{fig:deviations}
\end{figure*}

Two-photon resonances recorded with counter-propagating beams are intrinsically Doppler-free, as far as the first-order Doppler contribution is concerned.
The second-order Doppler, or relativistic Doppler, shift is given by:
\begin{equation}
    \Delta\nu_{\text{SODS}} = - \nu_0 \frac{\langle v^2 \rangle}{2c^2} .
    \label{eq:SODS}
\end{equation}
For room-temperature water molecules, with molecular mass $m\approx18$~u, the mean-square speed is $\langle v^2\rangle=3k_{\rm B}T/m=415\,700$~m$^2$\,s$^{-2}$, corresponding to a root-mean-square speed of 645 m\,s$^{-1}$.
Taking $\nu_0$ to be the per-photon TPA frequency near 1.39~$\upmu$m, Eq.~(\ref{eq:SODS}) gives $\Delta\nu_{\rm SODS}\approx-0.5$~kHz.
The rest-frame frequencies listed in Table~\ref{tab:final_frequencies} are therefore corrected upward by 0.5~kHz.
We note that a cold molecule selection mechanism may be active, by which the molecules spending a longer time in the laser beam have a larger probability to be excited via TPA~\cite{Lehmann2021}.
This would cause the second order Doppler shift to be smaller in magnitude than the computed value of $-$0.5 kHz.
In view of the small deviation, with respect to the quoted uncertainties in Table~\ref{tab:final_frequencies}, this cold molecule selection mechanism is neglected.

Coherent, non-sequential TPA Doppler-free resonances are produced from counter-propagating intracavity laser beams.
In such a case, there is no momentum transfer to the molecules:
\begin{equation}
    \vec{p} = \hbar \vec{k} + \hbar(-\vec{k}) = 0 ,
\end{equation}
and hence, there is no photon recoil effect to consider.

\vspace{0.3cm}

The final uncertainties listed in Table~\ref{tab:final_frequencies} thus follow from the zero-pressure intercept $\nu(0)$ of the weighted fit to Eq.~(\ref{eq:2d_fit}), in which the statistical uncertainties of Sec.~\ref{sec:metrology} enter as weights, or, for the lines without a measured pressure shift, from the statistical uncertainty augmented by the pressure-shift bound as described above.
All uncertainties represent $1\sigma$.

\section{Spectroscopic network analysis and comparison \texorpdfstring{\\}{ }with literature data sources}

The final frequencies of the TPA transitions, corrected for the systematic shifts arising from pressure and second-order Doppler effects, are given in the second column of Table~\ref{tab:final_frequencies}. 
Values are listed as per-photon TPA resonance frequencies, $\nu_{\rm TPA}=(E_e-E_g)/(2h)$, that is the on-resonance laser frequency.
These 13 TPA lines were then embedded into the ultraprecise H$_2{}^{16}$O network \cite{tobiasSpectroscopicnetworkassistedPrecisionSpectroscopy2020,dioufUltrapreciseRelativeEnergies2022,tobiasAllPathsLead2024,ubachsNetworkApproachAccurate2024,altmanPreciseFrequenciesH2162025} and analyzed \emph{via} the SNAPS (Spectroscopic-Network-Assisted Precision Spectroscopy) protocol~\cite{tobiasSpectroscopicnetworkassistedPrecisionSpectroscopy2020}.
Each of these TPA transitions adds a new state to the ultraprecise H$_2{}^{16}$O network, with uncertainties spanning a few $10^{-7}$ 
to a few $10^{-6}$~cm$^{-1}$.

Employing the Ritz principle \cite{1908Ritz}, the 13 new states give rise to 390 (dipole-allowed) SPA lines, of which 124 possess 298~K intensities exceeding $10^{-30}$ and 36 surpassing $10^{-26}$~cm~molecule$^{-1}$.
These lines enrich the benchmark H$_2{}^{16}$O line list \cite{tobiasSpectroscopicnetworkassistedPrecisionSpectroscopy2020,dioufUltrapreciseRelativeEnergies2022,tobiasAllPathsLead2024,ubachsNetworkApproachAccurate2024,altmanPreciseFrequenciesH2162025}, which now contains 5401 SPA lines, 3406 of which have intensities above $10^{-30}$ and 2373 above $10^{-26}$~cm~molecule$^{-1}$.
The outcome of this SNAPS analysis is placed in the Supplemental Material~\cite{SM}.\nocite{Ma1999,zeppenfeldDopplerfreeSpectroscopyWeak2007}

Of the 390 induced SPA transitions, 194 can be compared with previously measured lines included in the W2024 database, which form the basis of the W2024 predictions used in Table~\ref{tab:final_frequencies}.
These 194 Doppler-limited SPA lines originate from 10 sources \cite{86MaChCaFlb,98PoZoViTe,99CaJeVaBe,02ScLeCaBr,05ToNaZoSh,08ToTe,
11BeMiCa,12VaMiSeSi,18TaMiWaLi,21VaMiCa}, six of which \cite{86MaChCaFlb,99CaJeVaBe,02ScLeCaBr,05ToNaZoSh,08ToTe,12VaMiSeSi} supply more than five transitions each, allowing a meaningful systematic comparison for 187 lines.
As Fig.~\ref{fig:deviations} reveals, most of the deviations cluster around $-0.002$~cm$^{-1}$ (the underlying data are given in the Supplemental Material~\cite{SM}). 
The exceptions are some outliers that have inflated W2024  uncertainties due to weak intensities and blending with neighboring transitions.

For each of the six source datasets, a separate multiplicative recalibration factor $f$ was fitted by applying the factor to all line positions from that source and minimizing their differences from the corresponding SNAPS-based positions. 
Using the inverse squares of the W2024 uncertainties as statistical weights, the fitted factors are all slightly below unity, with the corresponding relative corrections lying in the narrow interval $1-f\in[0.9,2.0]\times10^{-7}$.
This mutual agreement among the six factors indicates a common calibration issue, which likely stems from their reliance on the same reference spectra.
Consistently, a joint fit to all 187 line positions yields a single calibration factor of $0.999\,999\,907\,8(25)$.
As this analysis attests, the updated ultrahigh-accuracy benchmark H$_2{}^{16}$O line list should prove to be a valuable asset for calibrating future Doppler-broadened measurements.

\section{Pressure and power characteristics of TPA and SPA transitions}
\label{PresPow}

\begin{figure*}[htbp]
    \centering
    \includegraphics[width=0.8\linewidth]{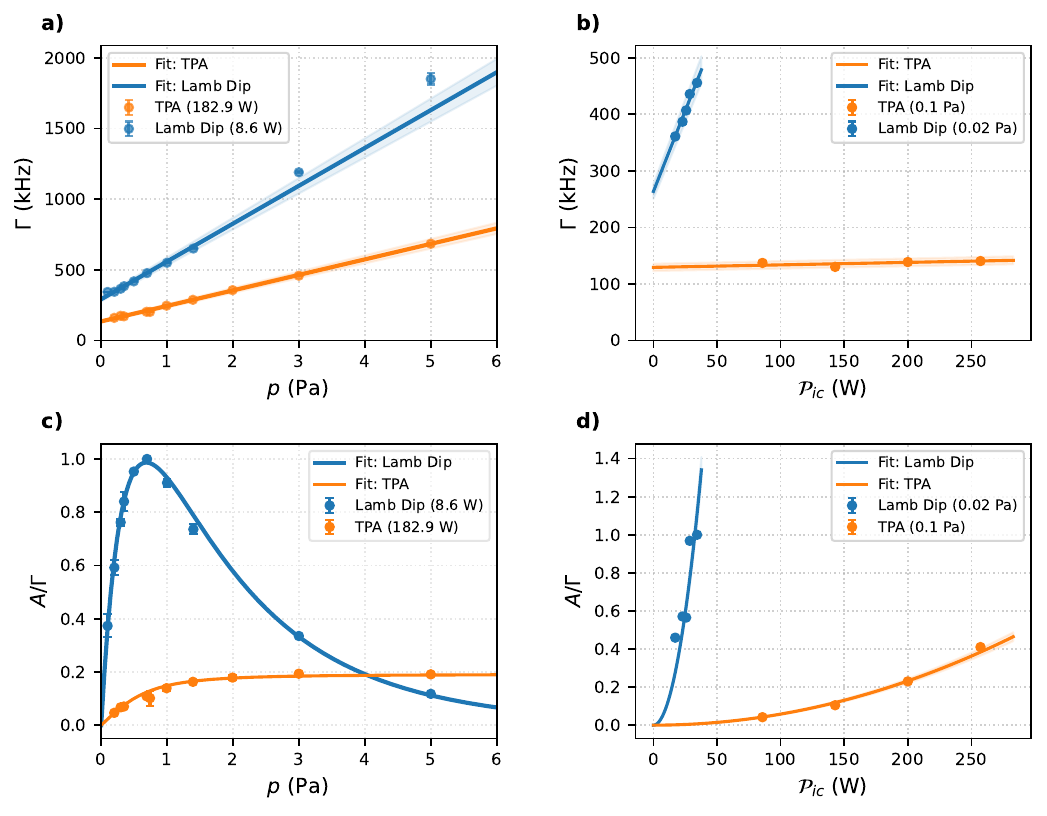}
    \caption{
        Pressure and power dependences of the linewidths and peak-absorption signals of the $(1\,2\,2)5_{3,2}\leftarrow(0\,0\,0)5_{1,4}$ TPA transition (TPA.1, orange) and the associated $(0\,2\,1)5_{3,3}\leftarrow(0\,0\,0)5_{1,4}$ SPA transition measured as a Lamb dip (LD, blue).
        Here, $A$ and $\Gamma$ are the line-shape scaling coefficient and FWHM linewidth, respectively, obtained from Eq.~\eqref{eq:fit_func}; $A/\Gamma$ is used as a proxy for the peak absorbance.
        Points and error bars represent the means and standard errors of repeated measurements, respectively, while the solid lines represent fits.
        (a) Linewidth versus pressure at fixed circulating powers of 183~W for TPA and 8.6~W for LD.
        The fitted zero-pressure intercepts are $\Gamma_{\rm TPA}(0,183~{\rm W})=134.9(8)$~kHz and $\Gamma_{\rm LD}(0,8.6~{\rm W})=291.7(8)$~kHz, with pressure-broadening coefficients $b_{p,\rm TPA}=109.8(3)$ and $b_{p,\rm LD}=267.9(14)$~kHz\,Pa$^{-1}$.
        (b) Linewidth versus circulating power at pressures of 0.1~Pa for TPA and 0.02~Pa for LD.
        The fitted power-broadening coefficients are $m_{P,\rm TPA}=0.044(17)$ and $m_{P,\rm LD}=5.70(19)$~kHz\,W$^{-1}$.
        (c) Peak-absorption proxy $A/\Gamma$ versus pressure.
        (d) Peak-absorption proxy $A/\Gamma$ versus circulating power.}
    \label{fig:systematics}
\end{figure*}

Figure~\ref{fig:systematics} summarizes systematic measurements of the linewidths and peak-absorption signals of a selected TPA transition (TPA.1) and its associated SPA transition. 
For this TPA resonance, the actual intermediate state is separated by 5.37~GHz from the virtual intermediate state.

\subsection{Line broadening}

Both TPA and SPA resonances, the latter measured as a saturated Lamb dip, are inherently Doppler-free. 
Their linewidths are therefore governed primarily by transit-time, pressure, and power broadening, while the experimentally fitted widths can additionally be affected by the finite wavelength-modulation excursion (65 kHz peak-to-peak).

To distinguish the two experimental series, we write the fitted FWHM as $\Gamma_X(p,P_{\rm ic})$, where $p$ is the pressure, $P_{\rm ic}$ is the circulating power, and $X=\mathrm{TPA}$ or $\mathrm{LD}$. 
The measurements in Figs.~\ref{fig:systematics}(a) and (b) probe separate one-dimensional sections through this dependence; no global two-dimensional linewidth model is assumed.

The pressure-dependent measurements in Fig.~\ref{fig:systematics}(a), recorded at fixed circulating powers $P_{\rm ic}$, are well described by:
\begin{equation}
    \Gamma_X(p,P_{\rm ic})=\Gamma_X(0,P_{\rm ic})+b_{p,X}p,
    \label{eq:pressure_broadening}
\end{equation}
where $\Gamma_X(0,P_{\rm ic})$ is the zero-pressure intercept at the power used for the corresponding series and $b_{p,X}$ is the pressure-broadening coefficient.
Under the respective fixed-power conditions, the fits in Fig.~\ref{fig:systematics}(a) show that the TPA resonance has both a smaller zero-pressure linewidth and a lower pressure-broadening coefficient than the SPA Lamb dip.
Consequently, the TPA resonance remains narrower over the investigated pressure range of $0.1$--$5$~Pa.

The complementary power-dependent measurements in Fig.~\ref{fig:systematics}(b), recorded at constant pressures $p$, are approximately linear over the investigated ranges and are described by:
\begin{equation}
    \Gamma_X(p,P_{\rm ic})=\Gamma_X(p,0)+m_{P,X}P_{\rm ic},
    \label{eq:power_broadening}
\end{equation}
where $\Gamma_X(p,0)$ is the zero-power intercept at the pressure of the corresponding series and $m_{P,X}$ is the measured power-broadening coefficient. 
The fits in Fig.~\ref{fig:systematics}(b) show that the TPA linewidth depends only weakly on circulating power, whereas the SPA Lamb dip exhibits clear power broadening.

For either resonance, we define the joint zero-pressure, zero-power linewidth as $\Gamma_{00,X}\equiv\Gamma_X(0,0)$.
For the SPA Lamb dip, the zero-power intercept measured at 0.02~Pa is 265~kHz.
Assuming that $b_{p,\rm LD}$ does not change appreciably over the modest saturation range, correcting this intercept for the residual pressure broadening gives $\Gamma_{00,\rm LD}\approx260$~kHz.

The measured linewidths and their extrapolated intercepts should be interpreted as effective FWHM parameters returned by the adopted line-shape fit rather than as intrinsic widths of the unmodulated resonances. 
Finite wavelength modulation affects the intrinsically cusp-like TPA profile particularly strongly~\cite{Lehmann2021,altmanSubmitted2026}, causing the fitted $\Gamma_{00,\rm TPA}$ to exceed the intrinsic transit-time width $\Gamma_t$. 
The broader, approximately Lorentzian SPA Lamb dip is less affected, although $\Gamma_{00,\rm LD}$ may still contain modulation-induced and other instrumental contributions.

\subsection{Peak-absorption signals}

For the derivative-of-dispersion line shape in Eq.~(\ref{eq:fit_func}), the fitted scaling coefficient $A$ is proportional to the product of the underlying peak absorbance and the linewidth $\Gamma$. 
Consequently, $A/\Gamma$ is proportional to the corresponding line-center absorbance within the adopted line-shape model. 
We therefore use $A/\Gamma$ as an experimental proxy for the peak absorbance of both the TPA and SPA resonances.

For the TPA resonance, we adopt the model presented by Liu et al.~\cite{liuMidinfraredCavityEnhancedTwoPhoton2025}, which gives the following pressure dependence of the line-center signal:
\begin{equation}
    S_{\rm TPA}(p)
    =\frac{p}{\sqrt{\left(\frac{\Gamma_t}{b_{p,\rm TPA}}\right)^2+p^2}} S_{0,\rm TPA},
    \label{eq:TPA_int}
\end{equation}
where $\Gamma_t$ is the intrinsic transit-time linewidth, $b_{p,\rm TPA}$ is the pressure-broadening coefficient, and $S_{0,\rm TPA}$ is the pressure-independent high-pressure limit of the TPA signal. 
Equation~(\ref{eq:TPA_int}) reproduces the measured pressure dependence well and yields $\Gamma_t/b_{p,\rm TPA}=0.81(3)$~Pa. 
Combined with the measured pressure-broadening coefficient of approximately 110~kHz\,Pa$^{-1}$, this gives $\Gamma_t=89(4)$~kHz, in reasonable agreement with the predicted intrinsic transit-time width of approximately 82~kHz~\cite{altmanSubmitted2026,Lehmann2021}. 
Its difference from the fitted zero-pressure intercept of approximately 135~kHz is attributed to the finite-modulation effect discussed above: $\Gamma_t$ is the intrinsic parameter entering Eq.~(\ref{eq:TPA_int}), whereas the intercept is an effective Lorentzian linewidth obtained from the modulation-broadened spectrum.

For the SPA Lamb dip, we use the following equation (see the Supplemental Material~\cite{SM}):
\begin{equation}
\begin{aligned}
    S_{\rm LD}(p)
    &=C_{\rm LD}\,p\,e^{-\kappa_{\rm LD}p}\\
    &\quad\times\left[
    \frac{1}{\sqrt{1+s_0R^2(p)}}
    -
    \frac{1}{\sqrt{1+2s_0R^2(p)}}
    \right].
\end{aligned}
\label{eq:LD_int}
\end{equation}
In fitting Eq.~(\ref{eq:LD_int}), $\Gamma_{00,\rm LD}\approx260$~kHz and $b_{p,\rm LD}=267.9$~kHz\,Pa$^{-1}$ are fixed to the independently determined linewidth parameters, while $C_{\rm LD}$, $\kappa_{\rm LD}$, and $s_0$ are adjustable. 
The fit gives $s_0\approx0.17$ and $\kappa_{\rm LD}\approx0.40$~Pa$^{-1}$.

As shown in Fig.~\ref{fig:systematics}(c), the SPA Lamb dip provides the stronger signal at low pressure but reaches a maximum around 1~Pa and subsequently decreases. 
By contrast, the TPA signal continues to increase toward a pressure-independent limiting value at higher gas densities.

\section{Scaling of the two-photon line strengths}
\label{sec:scaling}

As a starting point for the analysis of relative two-photon line strengths, we use the standard second-order expression for the TPA amplitude between a ground state $\ket{g}$ and an excited state $\ket{e}$~\cite{goppertMayerElementaryProcesses1931,mcclainTwoPhotonMolecular1977,lehmannResonanceEnhancedTwophoton2019}:
\begin{equation}
   A^{(2)}_{ge} = \sum_i \frac{\upmu_{gi}\cdot \upmu_{ie}}{E_i-E_g-\hbar\omega + i\hbar\gamma_{gi}^{(\omega)}} ,
   \label{Eq:rate}
\end{equation}
where the summation is over all possible intermediate quantum states $\ket{i}$ in the molecule. 
This equation is less general than that of Ref.~\citenum{demtroderLaserSpectroscopy2008}, and it assumes one-color two-photon excitation, with $\upmu_{jk}$ transition dipole moments.
The first three terms in the denominator can be written as:
\begin{equation}
    \Delta E= E_i-E_g-\hbar\omega
\end{equation}
where $\Delta E$ is the detuning from an intermediate real resonance in the molecule.
The $\gamma_{gi}^{(\omega)}$ in Eq.~(\ref{Eq:rate}), representing a damping term, may be ignored in the case of large detuning, \textit{i.e.}, detuning outside the one-photon line profile in excitation to the intermediate level $\ket{i}$.

\newcommand{\sm}{\text{--}}

\begin{table*}[ht] 
    \centering
    \caption{
        Computed values for the expected two-photon line strengths $Q_{\rm TPS}$ via Eqs.~(\ref{eq:qtps1}-\ref{eq:qtps3}) for all 13 lines measured, and identified in Table~\ref{tab:final_frequencies}.}
    \label{tab:qtps}
    \begin{tabular}{@{} l c c c c @{\hspace{1.5em}} c @{}} 
        \toprule
        Line tag & $Q_{\rm TPS}$ $(\times 10^{-22})$ & $\Delta\nu$/GHz & $S_{gi}$/cm\,molec$^{-1}$ & $A_{ig}$/s$^{-1}$ & $A_{ei}$/s$^{-1}$ \\ 
        \midrule
        TPA.1  & $\phantom{0}7.15$ & $\phantom{-}\phantom{00}5.37$ & $1.9\times 10^{\sm 23}$ & $2.6\times 10^{\sm 2}$           & $4.7\times 10^0\hphantom{^{\sm}}$ \\
        TPA.2  & $\phantom{0}4.63$ & $\phantom{-}\phantom{00}2.20$ & $2.9\times 10^{\sm 24}$ & $1.4\times 10^{\sm 2}$           & $3.3\times 10^0\hphantom{^{\sm}}$ \\
        TPA.3  & $15.5\phantom{0}$ & $\phantom{00}{-0.91}$         & $8.0\times 10^{\sm 24}$ & $2.0\times 10^{\sm 1}$           & $8.0\times 10^{\sm 1}$            \\
        TPA.4  & $12.4\phantom{0}$ & $\phantom{-}\phantom{0}11.75$ & $6.3\times 10^{\sm 22}$ & $7.7\times 10^{\sm 1}$           & $1.2\times 10^0\hphantom{^{\sm}}$ \\
        TPA.5  & $\phantom{0}1.27$ & $\phantom{0}{-10.97}$         & $1.4\times 10^{\sm 23}$ & $1.8\times 10^{\sm 2}$           & $5.0\times 10^0\hphantom{^{\sm}}$ \\
        TPA.6  & $\phantom{0}0.91$ & $\phantom{0}{-70.66}$         & $3.8\times 10^{\sm 21}$ & $1.0\times 10^1\hphantom{^{\sm}}$ & $5.3\times 10^{\sm 1}$            \\
        TPA.7  & $\phantom{0}0.58$ & $\phantom{0}{-14.09}$         & $5.4\times 10^{\sm 23}$ & $9.7\times 10^{\sm 2}$           & $9.5\times 10^{\sm 1}$            \\
        TPA.8  & $\phantom{0}0.68$ & $\phantom{-}\phantom{0}19.61$ & $2.3\times 10^{\sm 21}$ & $1.7\times 10^1\hphantom{^{\sm}}$ & $4.8\times 10^{\sm 2}$            \\
        TPA.9  & $\phantom{0}7.54$ & $\phantom{-}\phantom{0}41.45$ & $1.3\times 10^{\sm 20}$ & $1.7\times 10^1\hphantom{^{\sm}}$ & $4.6\times 10^{\sm 1}$            \\
        TPA.10 & $33.4\phantom{0}$ & $\phantom{00}{-0.34}$         & $9.0\times 10^{\sm 22}$ & $1.3\times 10^0\hphantom{^{\sm}}$ & $2.4\times 10^{\sm 3}$            \\
        TPA.11 & $\phantom{0}4.90$ & $\phantom{0}{-25.70}$         & $9.5\times 10^{\sm 22}$ & $2.1\times 10^0\hphantom{^{\sm}}$ & $1.5\times 10^0\hphantom{^{\sm}}$ \\
        TPA.12 & $\phantom{0}6.85$ & $\phantom{-}127.39$          & $3.2\times 10^{\sm 21}$ & $7.4\times 10^0\hphantom{^{\sm}}$ & $1.5\times 10^1\hphantom{^{\sm}}$ \\
        TPA.13 & $\phantom{0}2.52$ & $\phantom{-}\phantom{00}0.33$ & $1.9\times 10^{\sm 24}$ & $3.3\times 10^{\sm 3}$           & $5.3\times 10^{\sm 2}$            \\
        \bottomrule
    \end{tabular}
\end{table*}

Here we adopt an approach for the current study on water which assumes a single intermediate level governing the intensity of the TPA resonances.
That leads to a proportionality relation for the two-photon line strength, corresponding to the absolute square of the amplitude defined above:
\begin{equation}
    Q_{\rm TPS} \sim  P_{\rm g}  
    \left|  \frac{\langle g|\upmu|i\rangle\langle i|\upmu|e\rangle} {\Delta E} \right|^2 ,
    \label{eq:qtps1}
\end{equation}
where $P_{\rm g}$ represents the Boltzmann population factor for the ground state probed via two-photon absorption.
For a calculation of such relative two-photon line strengths $Q_{\rm TPS}$, it is noted that the product of factors involving the ground state, which scale with the line intensities for one photon transitions, are computed using Eq.~(3) of Barber et al.~\cite{barberHighaccuracyComputedWater2006} with underlying physical quantities, including the partition function, based on the POKAZATEL database~\cite{polyanskyExoMolMolecularLine2018}:
\begin{equation}
    S_{gi} \sim P_{\rm g}  |\langle g|\upmu|i \rangle|^2.
\end{equation}
The values of $S_{gi}$ are therefore accurately known for transitions connecting most of the thermally populated lower states to levels in the fourth polyad of H$_2{}^{16}$O, defined by $P=2v_1+v_2+2v_3=4$ (P4).

The values for the squared dipole moments $|\langle i|\upmu|e\rangle|^2$, proportional to the Einstein-$A_{ei}$ coefficient for the transition, are obtained from the POKAZATEL line list for the H$_2{}^{16}$O species ~\cite{polyanskyExoMolMolecularLine2018}, which is part of the ExoMol database.
Computation of $Q_{\rm TPS}$ then follows \textit{via}:
\begin{equation}
     Q_{\rm TPS} \sim  \frac{S_{gi}  A_{ei}}{|\Delta E|^2} .
     \label{eq:qtps3}
\end{equation}
A closely related detuning-based scaling was previously used to predict strong Doppler-free rovibrational TPA transitions in SF$_6$~\cite{herlemontDopplerfreeSpectrum1998}.
Since we are mainly concerned with the relative intensities between various two-photon transitions, we leave out the units for the $Q_{\rm TPS}$ values.
Results for the computed $Q_{\rm TPS}$ values are listed in Table~\ref{tab:qtps}.
Table~\ref{tab:qtps} also includes the values for detuning $\Delta \nu=\Delta E /h$, the line strength $S_{gi}$ for the lower transition, as well as the Einstein-$A$ coefficients.
The latter values are obtained from existing databases, as noted above.

\begin{figure}[htbp]
    \centering
    \includegraphics[width=1\linewidth]{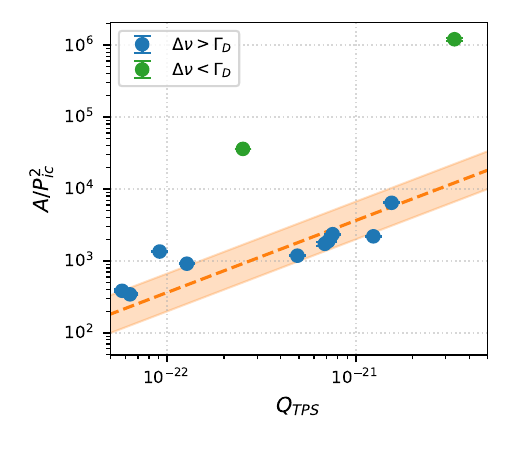}
    \caption{
        Experimental TPA signal amplitudes, normalized by the square of the intracavity circulating power, $A/P_{\rm ic}^{2}$, plotted as a function of the predicted two-photon strength parameter $Q_{\rm TPS}$.
        Division by $P_{\rm ic}^{2}$ accounts for the observed quadratic dependence of the TPA signal amplitude on intracavity power.
        Blue points represent far-detuned transitions with $|\Delta\nu|>{\rm FWHM}_{\rm D}$, whereas green points represent near-resonant transitions with $|\Delta\nu|<{\rm FWHM}_{\rm D}$.
        The dashed orange line shows a proportional fit through the origin to the far-detuned transitions.}
\label{fig:QTPS_NormA}
\end{figure}

The computed line-strength values are tested experimentally against the fitted line-shape coefficient $A$ in Eq.~(\ref{eq:fit_func}), which serves as a proxy for the integrated TPA strength.
The fitted values, obtained at 2~Pa and normalized by the square of the intracavity circulating power, are plotted logarithmically against $Q_{\rm TPS}$ in Fig.~\ref{fig:QTPS_NormA}.
The dashed line is a proportional fit through the origin to the TPA lines.
The measured intensities follow $Q_{\rm TPS}$ well except for TPA.10 and TPA.13, for which the intermediate-state detuning lies within the Doppler width of a corresponding single-photon transition ($\sim 635$ MHz FWHM in water at 1.39 $\upmu$m).
Their intensities exceed the proportional-fit prediction by factors of approximately 98 and 38, respectively.

\begin{table}[t!] 
    \centering
    \caption{\label{tab:res-int}
        Computation of $Q_{\rm TPS}$ values for intermediate levels in the P4 polyad, their excitation energies and detunings ($\Delta\nu$) enhancing the $(0\,0\,4)0_{0,0} \leftarrow (0\,0\,0)0_{0,0}$ (TPA.12) two-photon transition. 
    }
    \begin{tabular}{l c r c} 
    \toprule
    Level &  Energy/cm$^{-1}$ & $\Delta\nu$/GHz &  $Q_{\rm TPS}$ \\ 
    \midrule
    $(1\,0\,1)1_{0,1}$ & 7273.00 & +127 & $6.8 \times 10^{-22}$\\
    $(2\,0\,0)1_{1,1}$ & 7236.81 & $-958$ &  $2.7 \times 10^{-26}$\\    
    $(0\,2\,1)1_{0,1}$ & 6895.15 & $-11\,200$ & $1.3 \times 10^{-30}$ \\
    $(0\,0\,2)1_{1,1}$ & 7479.64 & $+6\,632$ & $4.3 \times 10^{-31}$\\
    $(1\,2\,0)1_{1,1}$ & 6818.31 & $-13\,504$ & $5.9 \times 10^{-34}$ \\
    $(0\,4\,0)1_{1,1}$ & 6194.79 & $-32\,197$ & $7.4 \times 10^{-38}$\\
    \bottomrule
    \end{tabular}
\end{table}

In the above analysis, as well as in previous studies on two-photon absorption in the rovibrational structure of molecules~\cite{lehmannResonanceEnhancedTwophoton2019,zhaoDopplerfreeTwophotonCavity2020,liuTraceMolecularDetection2025,tanDetecting14CO2Twophoton2026}, it was assumed that a single intermediate level enhances the two-photon excitation process. 
However, the quantum structure of the asymmetric top water molecule is much denser than that of the linear molecules treated thus far,
which may give rise to multiple intermediate resonances contributing to signal enhancement. 
For the specific example of the $(0\,0\,4)0_{0,0} \leftarrow (0\,0\,0)0_{0,0}$ resonance (TPA.12), a variety of intensity enhancing intermediate states and their detunings are listed in Table~\ref{tab:res-int}.
The list only comprises levels in the P4 polyad.
More intermediate resonances, albeit at much larger detunings, exist in the dense level structure of H$_2$O.
Based on the values of $Q_{\rm TPS}$ listed in Table~\ref{tab:res-int}, the predicted contributions from all other intermediate-state pathways are more than four orders of magnitude smaller than that of the dominant pathway and can therefore be neglected.

\section{Scaling of the two-photon line strengths in the near-resonant case}
\label{sec:nearres}

The above computation of $Q_{\rm TPS}$ does not apply to the special cases, where the detuning of the intermediate level is less than the Doppler width, i.e., for the TPA.10 and TPA.13 resonances.
In such cases, there is a certain velocity class for which both single-photon transitions $|g\rangle \rightarrow |i\rangle$ and $|i\rangle\rightarrow |e\rangle$ making up the two-photon transition are in full resonance~\cite{Bjorkholm1976,Hodgkinson1977,Woerdman1978}. 
These resonances are produced by each of the two counter-propagating laser beams, with the intermediate state detuning shifted by the one-photon Doppler term.
At a wavelength of $\lambda=$ 1.39 $\mu$m the detuning of 0.33 -- 0.34 GHz of transitions TPA.10 and TPA.13 can be compensated by a longitudinal velocity of $v_z \approx 460-470$ m\,s$^{-1}$, which is only moderately larger than the one-dimensional thermal rms velocity, $\sqrt{k_{\rm B}T/m}\approx372~\mathrm{m\,s^{-1}}$, of water molecules at 300~K.
As a consequence the overall 3-dimensional velocity of the molecules contributing to the TPA signal in the near-resonant case is somewhat higher than in the non-resonant case, leading to a slightly larger second order Doppler shift, estimated at $-$0.6 kHz. 
The TPA transitions TPA.10 and TPA.13 are corrected for this value. Again, a possible effect of cold molecule selection is not incorporated.
Velocities in both directions $\pm v_z$ produce the resonant phenomenon, with one photon absorbed from each beam, hence not producing a recoil shift, just as in the non-resonant case.

The detuning by the first order Doppler term supports the plausibility of the enhancement scheme in which only a fraction of the molecules in the velocity distribution produces most of the TPA intensity, adding to the intensity of the non-resonant case.
In the following, we are only concerned with the relative enhancement with respect to the computation of the non-resonant case as in Eq.~(\ref{eq:qtps3}).

For such a computation, integration over all longitudinal velocity components $v_z$ in the Maxwell-Boltzmann distribution must be considered. 
Neglect of the intermediate-state coherence width $\gamma_{gi}^{(\omega)}$ is no longer allowed.
Then Eq.~(\ref{eq:qtps3}) can be approximated by:
\begin{equation}
    Q_{\rm TPS} \sim  S_{gi}  A_{ei}
    \int_{-\infty}^{\infty} \frac{1}{h^2}
    \frac{f(v_z)dv_z} {(\Delta \nu - v_z/\lambda)^2 + \bigl(\gamma_{gi}^{(\nu)}\bigr)^2}.
    \label{eq:qtps4}
\end{equation}
Further, $f(v_z)$ is the normalized one-dimensional velocity distribution, $\Delta\nu$ is the laboratory-frame detuning of the laser from the lower one-photon transition, $\lambda$ is the laser wavelength, and $\gamma_{gi}^{(\nu)}$ is the homogeneous half-width at half maximum (HWHM) of the intermediate optical coherence ($\gamma_{gi}^{(\nu)}= \gamma_{gi}^{(\omega)}/2\pi$), expressed in frequency units.

Introducing $\delta=v_z/\lambda$ a Gaussian function $G_{\rm D}$ for the velocity distribution per unit $\delta$, this can be rewritten as:
\begin{equation}
    Q_{\rm TPS} \sim  S_{gi}  A_{ei}
    \int_{-\infty}^{\infty} \frac{1}{h^2}
    \frac{G_{\rm D}(\delta)d\delta} {(\Delta \nu - \delta)^2 + \bigl(\gamma_{gi}^{(\nu)}\bigr)^2} .
    \label{eq:qtps5}
\end{equation}
The Lorentzian factor in the integrand peaks sharply at $\delta=\Delta\nu$.
If $\gamma_{gi}^{(\nu)}$ is much smaller than the Doppler width $\mathit{\Gamma}_{\rm D}$, the Doppler distribution changes negligibly across the narrow Lorentzian, yielding:
\begin{equation}
    Q_{\rm TPS} \sim  S_{gi}  A_{ei} G_{\rm D}(\Delta\nu)
    \int_{-\infty}^{\infty} \frac{d\delta} {(\Delta \nu - \delta)^2 + \bigl(\gamma_{gi}^{(\nu)}\bigr)^2} ,
    \label{eq:qtps6}
\end{equation}
which can be evaluated to:
\begin{equation}
    Q_{\rm TPS} \sim  S_{gi}  A_{ei} \pi G_{\rm D}(\Delta\nu) / h^2 \gamma_{gi}^{(\nu)}
    \label{eq:qtps7}
\end{equation}
Relative to the far-detuned expression $Q_{\rm TPS} \sim S_{gi}A_{ei}/(\Delta E)^2$, the enhancement is:
\begin{equation}
    X_e \approx \pi \Delta\nu^2 G_{\rm D}(\Delta\nu)/\gamma_{gi}^{(\nu)}. 
\end{equation}

For the present H$_2{}^{16}$O measurements, the Doppler FWHM at 300~K is approximately 635~MHz.
At the detunings of $|\Delta\nu|=330$--$340$~MHz, the normalized Doppler distribution has values of $G_{\rm D}(\Delta\nu)\approx(6.7$--$7.0)\times10^{-4}$~MHz$^{-1}$, giving $\pi\Delta\nu^2G_D(\Delta\nu)\approx240$~MHz.
Using the expression above, the observed enhancement factors $X_e$ of approximately 98 and 38 for TPA.10 and TPA.13 correspond to phenomenological effective intermediate-coherence HWHM values of $\gamma_{gi}^{(\nu)}\approx2.5$ and $6.3$~MHz, respectively. 

These inferred MHz-scale values should not be identified with either the narrow Doppler-free TPA linewidth or the field-free, lifetime-limited width of the intermediate optical coherence. The latter is expected to be orders of magnitude smaller; consequently, $\gamma_{gi}^{(\nu)}$ should be regarded here only as a phenomenological parameter that absorbs unmodeled strong-field and relaxation dynamics, as well as limitations of the simplified treatment. The present measurements do not allow these contributions to be separated.

A unified quantitative description of the near-resonant and far-detuned regimes would require Doppler averaging of a three-level optical-Bloch model that explicitly includes the two counterpropagating fields, the Rabi coupling of both transitions, saturation, and the intermediate-state population~\cite{lehmannResonanceEnhancedTwophoton2019,Xia1981,Jiang2021}. 
Such a treatment is outside the scope of the present manuscript, but would also allow the direct non-resonant and the stepwise contributions to the observed enhancement to be distinguished~\cite{Tan2024}.

Control measurements using wavelength-modulated cavity-enhanced absorption spectroscopy (wm-CEAS) showed no measurable change in the TPA amplitude when the 404-MHz modulation sidebands were switched off, providing no evidence for sideband-assisted enhancement under the present experimental conditions.

\section{Conclusions}
\label{sec:conclusions}
The experimental technique wm-NICE-OHMS is shown to be a sensitive and precise method for highly accurate two-photon absorption (TPA) measurements. 
In this study, TPA resonances could be measured at pressures reduced to 0.1 Pa, where pressure shifts and broadenings become negligibly small.
We have demonstrated the capability for systematic measurement of TPA for 13 transitions in H$_2{}^{16}$O, of which seven were established with kHz accuracy, allowing the precise determination of energy levels in the overtone spectral range. 
The asymmetric-top water molecule, with its dense quantum level structure, is found to exhibit a rich variety of possible TPA transitions.

The spectroscopic results yield accurate values (with an accuracy of a few kHz) of level energies at $14\,000$ cm$^{-1}$ excitation, showing that predictions from prevailing spectroscopic measurements covering those levels in spectroscopic networks are off by approximately $0.001-0.002$ cm$^{-1}$. 
The very limited data set of transitions probing this energy region at few-kHz accuracy can be utilized to predict accurate frequencies of 390 single-photon transitions probing this energy region. 
Moreover, it serves as a basis to correct the transition frequencies of 194 Doppler-broadened water lines measured previously in a number of studies.

The presently observed TPA transition frequencies can in future be used to build a kHz-accuracy spectral network in the region of $14\,000$ cm$^{-1}$ of excitation energy. This will be of interest once highly accurate one-photon transition frequencies become available in this energy range, through Lamb-dip measurements at 715 nm: combined with the TPA transitions, these would form closed cycles in the network, providing a direct consistency check between the TPA and Lamb-dip frequencies.

A key finding of this study is that two-photon transitions that are off-resonant from an intermediate level at the one-photon level follow the predicted strengths from known one-photon Einstein-$A$ coefficients and known detunings.
However, a separate class of TPA transitions is also found, whereby the intermediate level overlaps with the corresponding one-photon
transition halfway through the TPA energy spacing.
The strongest observed TPA is also of this kind.
Such resonant TPA transitions, with their strongly enhanced sensitivity, may be used for trace gas sensing.

\section*{Supplemental Material}

Six Tables (S1 - S6) formatted in ASCII are included in the Supplemental Material~\cite{SM} presenting lists of transition frequencies and additions to the spectral network of the rovibrational structure of the water molecule as resulting from the highly precise spectroscopic study.
In addition, a document (S7) is included on the analysis of linestrengths of SPA Lamb dips as a function of pressure.

\section*{Data availability}
All relevant data are included in the manuscript combined with the Supplemental Material.

\section*{Acknowledgements}

The work was supported by the Fonds de la Recherche Scientifique – FNRS (CDR grant no. J.0124.26 and MIS grant no. F.4038.24).
FMJC is a Chargé de recherche at the Fonds de la Recherche Scientifique – FNRS. 
ASB is supported by a Marie Curie fellowship provided by the EU Horizon 2023 program.
CL thanks the support of the Région Wallonne and LAS\&O. 
With the support of the Walloon Region - SPW-EER - Project PTE VOLET SPATIAL - Grant agreement no. 2110235.
The work performed in Budapest received support from the National Research, Development, and Innovation Office of Hungary (NKFIH, grant no. 152791).

\newpage
\bibliography{H2O_TPA_betterBibTeX}

\end{document}